\documentclass[conference]{IEEEtran}

\usepackage[T1]{fontenc}
\usepackage[utf8]{inputenc}
\usepackage{cite}
\usepackage{amsmath,amssymb,amsfonts}
\usepackage{algorithmic}
\usepackage{graphicx}
\usepackage{textcomp}
\usepackage{xcolor}
\usepackage{booktabs}
\usepackage{array}
\usepackage{tabularx}
\usepackage{float}
\usepackage{url}
\usepackage{hyperref}
\hypersetup{hidelinks}

\newcolumntype{L}[1]{>{\raggedright\arraybackslash}p{#1}}
\newcolumntype{C}[1]{>{\centering\arraybackslash}p{#1}}


\usepackage{fancyhdr}
\fancypagestyle{firstpage}{
    \fancyfoot[L]{XXX-X-XXXX-XXXX-X/26/\$31.00~\copyright2026 IEEE \hfill}
}

\begin{document}

\title{Impact of Renewable Energy Penetration on\\ Data Center Reliability: A Coupled\\ Electrical and Thermal Simulation Framework}
\author{
  \IEEEauthorblockN{Mariamawit Gashahun Arega}
  \IEEEauthorblockA{
    \textit{Electrical and Computer Engineering}\\
    \textit{Carnegie Mellon University Africa}\\
    Kigali, Rwanda\\
    mariamawitarega6@gmail.com
  }
  \and
  \IEEEauthorblockN{Jesse Thornburg}
  \IEEEauthorblockA{
    \textit{College of Engineering, Carnegie Mellon University, USA}\\
    Research Fellow, Kigali Collaborative Research Centre, Rwanda \\
    Faculty Affiliate, Scott Institute for Energy Innovation at CMU  \\
    jthorn@alum.mit.edu
  }
  \and
  \IEEEauthorblockN{Chisom Ogbogu}
  \IEEEauthorblockA{\centerline{Carnegie Mellon University Africa, Kigali, Rwanda}\\
Carnegie Mellon University, Pennsylvania, USA\\
ceogbogu@alumni.cmu.edu}
}
\maketitle
\thispagestyle{firstpage}
\begin{abstract}
As power grids displace synchronous generation with inverter-based
renewables, system inertia falls and frequency becomes harder to
regulate, posing a reliability risk to mission-critical infrastructure
such as data centers whose cooling depends on uninterrupted supply.
This paper presents a unified MATLAB/Simulink framework that couples an
inertia-dependent grid model to an actively-managed data center,
linking grid-side frequency dynamics to facility-side electrical backup
logic and first-order cooling thermal dynamics. Renewable penetration
is modeled by generation substitution: total installed capacity is held
fixed while renewable capacity replaces conventional capacity, and the
system inertia constant is scaled down with the remaining synchronous
generation through a reduced-order relation. The framework is exercised deterministically and then
through a Monte~Carlo sensitivity analysis of 50 independent stochastic
realizations at each of nine penetration levels from 5\% to 90\%, over
a 300-second horizon. The results reveal a sharp, monotonic reliability
transition governed by inertia: thermal failure, defined by the ASHRAE
40$^{\circ}$C Class~A2 limit, never occurs at or below 50\%
penetration, rises through a transition band (30\% failure probability
at 55\%, 58\% at 60\%), and saturates near certainty
beyond 70\%, with peak temperature increasing and becoming more
variable. The three-stage backup architecture
(10~MW/100~kWh battery bridge, 20~MW standby generator, grid) survives
individual disturbances, but under low inertia the cooling system
cannot dissipate the accumulated heat between repeated events. These
findings quantify a concrete penetration threshold for data center
reliability and motivate coordinated grid-and-facility planning in
markets pursuing aggressive renewable targets.
\end{abstract}

\section{Introduction}

The global digital transformation has led to an unprecedented surge
in energy demands on data centers, which now function as the central
nervous system of modern society. As noted by Ma~et~al.,
the accurate modeling of energy consumption in these facilities is the
foundational step toward improving efficiency in the age of the Energy
Internet ~\cite{ma2021}. Because data centers operate continuously (24/7), their carbon footprint has become a focal point for environmental policy, accelerating the aggressive integration of Renewable Energy (RE) sources such as wind and solar power.

However, the transition to green energy is not without technical
peril. Unlike conventional synchronous generators, RE sources are
inverter-based and contribute little physical inertia. As discussed by
Li~et~al., high penetration levels can lead to severe
voltage instability and reliability deterioration in distribution
networks ~\cite{li2019}. The central physical concern of this study is the reduction
of system inertia that accompanies the displacement of synchronous
machines: as inertia falls, a given power imbalance produces a larger
frequency excursion, the grid becomes harder to stabilize, and
disturbances propagate more readily to sensitive downstream loads. This
study examines a microgrid configuration in which a 20~MW data center
load is supplied by a generation mix whose composition shifts from
conventional to renewable as penetration increases, with total
installed capacity held fixed at 40~MW. Renewable penetration is varied
from 5\% to 90\% to systematically assess reliability degradation.

The IEA reports that renewables accounted for over 30\% of global electricity generation in 2023, a sign of the transition toward
majority renewable electricity~\cite{iea2023}. Thus it is critical to understand how reduced-inertia grid operation affects data center cooling infrastructure. Cooling failure results in disrupted business operations and significant revenue loss~\cite{uptime2022}. Data centers rely on layered backup systems, including uninterruptible power supplies (UPS), battery storage, and standby generators, but the effectiveness of these systems under increasingly low-inertia grid conditions remains an open research question.

Existing studies have largely examined power system reliability and
data center resilience independently. There is limited work
integrating grid-level dynamics with data center operational
dynamics, particularly including thermal effects from cooling system
failures. This paper addresses this gap by developing a coupled
simulation framework linking inertia-dependent grid behavior to both
electrical and thermal reliability outcomes. The framework is
implemented in MATLAB/Simulink and produces quantitative metrics
including thermal failure probability, peak temperature distributions,
and battery State of Charge (SOC) profiles.

The main contributions of this work are:
\begin{itemize}
  \item A unified MATLAB/Simulink model combining stochastic renewable
    generation (solar and wind), an inertia-dependent swing-equation
    grid core, grid disturbance generation, three-stage data center
    backup logic, and first-order thermal dynamics.
  \item A physically grounded representation of renewable penetration
    by \emph{generation substitution with inertia scaling}, in which
    rising penetration reduces synchronous capacity and system inertia,
    so that reliability degradation emerges from the generation mix.
  \item A Monte~Carlo sensitivity analysis (50 stochastic realizations
    per level across 5\%--90\% penetration) that quantifies the
    failure-probability transition and its statistical spread, rather
    than relying on single deterministic runs.
\end{itemize}

\section{Background of Study}

\subsection{Renewable Integration and Grid Stability}

The increasing penetration of renewable energy sources introduces
variability and uncertainty into power systems, impacting both
frequency and voltage stability. Unlike conventional synchronous
generators, inverter-based renewable sources contribute limited
inertia to the network, making the system more susceptible to
disturbances~\cite{iea2023}. As synchronous machines are displaced,
the system inertia constant falls, which increases both the rate of
change of frequency (RoCoF) and the magnitude of frequency excursions
following a disturbance. High renewable penetration can therefore lead
to increased frequency deviations and reduced system resilience during
contingency events. MATLAB is often used to probabilistically model the effects of introducing volatile renewable generation into power systems and to optimize control methods that address the volatility~\cite{powerafrica16,acm,powerafrica17}.

Yan~et~al. identify that technical standards for RE
integration are evolving from simple connect-and-forget approaches to
requiring active participation in grid frequency and voltage
regulation~\cite{yan2019}. The intermittent and random nature of wind and solar power changes the power flow characteristics of traditional radial networks, often necessitating voltage control devices or energy storage systems to maintain stability~\cite{li2017voltage}.

\subsection{Data Center Load Modeling}

The modeling of data center loads has evolved from simple static
estimates to complex, data-driven dynamic simulations.
Ma~et~al. highlight that heterogeneous
servers---those using different hardware architectures---exhibit
varying energy characteristics even under identical CPU loads~\cite{ma2021}. This
variability means that a nominal 20~MW peak load is rarely a flat
signal; it fluctuates stochastically based on computational
demand~\cite{ma2021,zhang2013}. When these loads are coupled to
renewable grids, the complexity increases substantially, as both the
supply and demand sides exhibit dynamic behavior.

Koomey documented a doubling of data center
electricity consumption between 2005 and 2010, a trend that has
continued alongside the explosion in cloud computing and AI workloads~\cite{koomey2011}.
This growth trajectory makes the reliability implications of renewable
integration increasingly important at a societal scale.

\subsection{Thermal Dynamics and Reliability}

The thermal dynamics of data centers are modeled using energy balance
equations, where temperature evolution depends on IT heat generation,
cooling power, and passive ambient exchange~\cite{vasques2019}. Loss
of cooling, even for short durations, can lead to rapid temperature
increases and potential equipment failure. Despite its importance,
thermal behavior is frequently neglected in power-system reliability
studies, which tend to focus exclusively on voltage and frequency
metrics.

\subsection{Gap in Existing Literature and Distinction from Prior Work}
\label{sec:gap}

A systematic review of the literature reveals that studies on
renewable grid reliability~\cite{li2019,yan2019,li2017voltage,li2020escr}
and studies on data center
resilience have been
conducted largely in isolation~\cite{ma2021,zhang2013,vasques2019,wu2017}. Power-system reliability studies model
frequency and voltage dynamics in detail but treat the data center as a static load; data center resilience studies model the facility in detail but represent the grid as an ideal or simply-disturbed source~\cite{prodan2025generative}.
The few studies that examine both tend to treat the data centre as a passive load rather than a system with active backup logic and coupled thermal dynamics.

The present work is distinguished from the data center load models of Ma~et~al. and Zhang~et~al. in both scope
and purpose ~\cite{ma2021,zhang2013}. Those works develop detailed energy-consumption models of
heterogeneous servers under computational load; we do not reproduce
their server-level models, and our facility is represented at the
aggregate level (a 20~MW IT heat load) precisely so that the analytical
focus can be placed on the \emph{electro-thermal coupling} that those
works do not address. In contrast to~\cite{ma2021} and~\cite{zhang2013}, the data
center here is an active system: it contains a three-stage backup
hierarchy (UPS battery, standby generator, grid) with explicit
switching logic, and its cooling system is governed by first-order
thermal dynamics that feed back into the reliability outcome. Our
contribution is therefore not a new server load model but the coupling
of an active-backup, thermally-resolved data center to an
inertia-dependent renewable grid, and the quantification---via
Monte~Carlo sensitivity analysis---of how the renewable penetration
level governs the resulting thermal failure probability. 

\section{Methodology}

The simulation was constructed in MATLAB/Simulink using
interconnected subsystems that capture both the physics of the grid
and the thermodynamics of the data center facility. The overall model
architecture is described in the following subsections.
\begin{figure}[H]
    \centering
    \includegraphics[width=\linewidth]{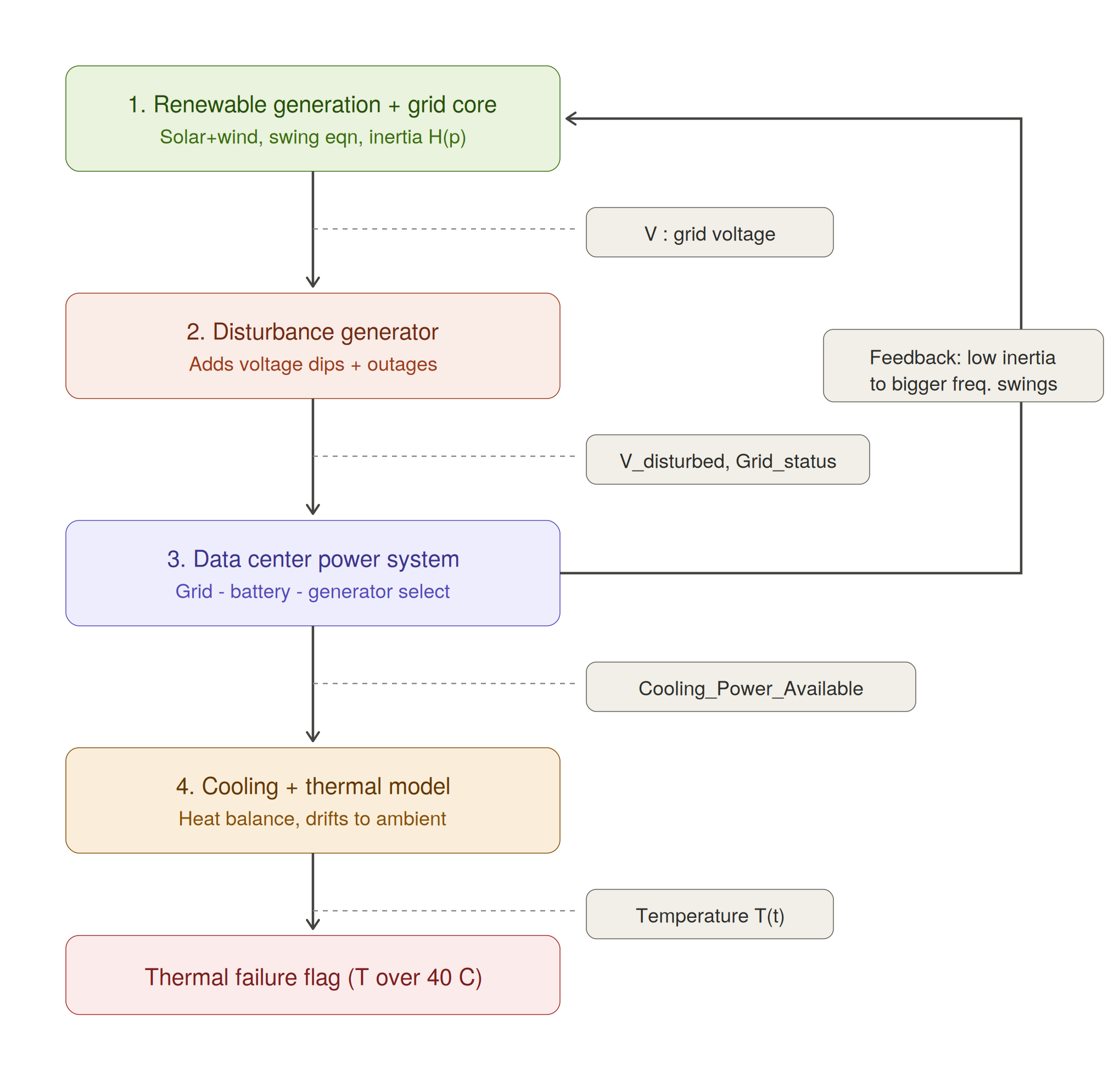}
    \caption{ Simulink system flowchart}
    \label{fig:mc_pfail}
\end{figure}
\subsection{Simulation Parameters and System Configuration}

The model represents a medium-scale data center connected to a
renewable-integrated grid. Total installed generation capacity is held
fixed at 40~MW; the penetration level sets the split between renewable
and conventional capacity. Table~\ref{tab:params} lists all key
parameters used throughout the simulation.

\begin{table}[H]
  \centering
  \caption{Simulation Parameters and System Configuration}
  \label{tab:params}
  \renewcommand{\arraystretch}{1.25}
  \begin{tabular}{L{4.2cm} L{3.6cm}}
    \toprule
    \textbf{Parameter} & \textbf{Value / Setting} \\
    \midrule
    Total Installed Capacity           & 40~MW (fixed) \\
    Conventional Generation (rated)    & 40~MW at 0\% pen.\ (decreases) \\
    Renewable Capacity                 & 0--36~MW (solar + wind) \\
    Total IT \& Facility Load          & 20~MW \\
    Battery Power Rating               & 10~MW \\
    Battery Energy Capacity            & 100~kWh \\
    Battery Bridge Duration (theory)   & $\approx$18~s \\
    Standby Generator Power            & 20~MW \\
    Generator Startup Delay            & 5~seconds \\
    Initial Data Center Temperature    & 25$^{\circ}$C \\
    Ambient Temperature ($T_\text{amb}$) & 30$^{\circ}$C \\
    Thermal Stress Warning             & 35$^{\circ}$C \\
    Thermal Failure Threshold          & 40$^{\circ}$C \\
    Inertia Constant $H$               & 5.77 (5\% pen.)\ $\to$ 1.95 (90\% pen.) \\
    Total Simulation Duration          & 300~seconds \\
    Renewable Penetration Levels       & 5\%--90\% \\
    Monte~Carlo Runs per Level         & 50 \\
    \bottomrule
  \end{tabular}
\end{table}

\subsection{Penetration as Generation Substitution}
\label{sec:substitution}

Renewable penetration $p$ is defined as the ratio of renewable
capacity to total installed capacity, with the total held constant at
$P_\text{total} = 40$~MW:
\begin{equation}
  p = \frac{P_\text{RE}}{P_\text{total}}, \qquad
  P_\text{conv} = (1-p)\,P_\text{total}.
  \label{eq:penetration}
\end{equation}
As penetration rises, renewable capacity $P_\text{RE}$ (split evenly
between solar and wind) increases while synchronous conventional
capacity $P_\text{conv}$ decreases. Crucially, the system inertia
constant is tied to the remaining synchronous generation,
\begin{equation}
  H(p) = H_\text{min} + (H_\text{full} - H_\text{min})
         \frac{P_\text{conv}}{P_\text{total}},
  \label{eq:inertia}
\end{equation}
with $H_\text{full}=6$ at zero penetration and a floor
$H_\text{min}=1.5$ retained to represent residual converter-based and
load inertia. Equation~\eqref{eq:inertia} is a reduced-order
representation of inertia reduction: rather than resolving the
electromagnetic dynamics of individual machines, it captures the
first-order effect that aggregate system inertia scales with the share
of online synchronous capacity, calibrated so that $H$ falls from
$5.77$ at 5\% penetration to $1.95$ at 90\% penetration. This
formulation ensures that the destabilizing effect of high
penetration---reduced inertia and the consequent larger frequency
excursions---\emph{emerges} from the generation mix through the swing
equation~\eqref{eq:swing}, rather than being prescribed by the modeler.
The stochastic disturbance amplitude is held fixed across all
penetration levels (Section~\ref{sec:disturbance}); it is therefore the
changing inertia, not a hand-tuned noise term, that drives the
reliability transition reported in Section~\ref{sec:results}.

\subsection{Battery Sizing Justification}

The theoretical backup duration of the 10~MW / 100~kWh battery under
full load is:
\begin{equation}
  t_\text{bridge} = \frac{E_\text{battery}}{P_\text{load}}
                  = \frac{100~\text{kWh}}{20~\text{MW}}
                  = 0.0025~\text{h} \approx 18~\text{s}
  \label{eq:battery}
\end{equation}
This result is intentional and reflects standard industry practice
for UPS systems in data centers. Mission-critical facilities do not
rely on battery storage for extended backup---that role is fulfilled
by standby diesel generators. Instead, UPS batteries serve as
short-term bridging devices: they must sustain the load only for the
duration of the generator startup sequence, which typically ranges
from 3 to 20~seconds for modern standby generators.

\subsection{Renewable Generation Subsystem}
\begin{figure}[H]
    \centering
    \includegraphics[width=\linewidth]{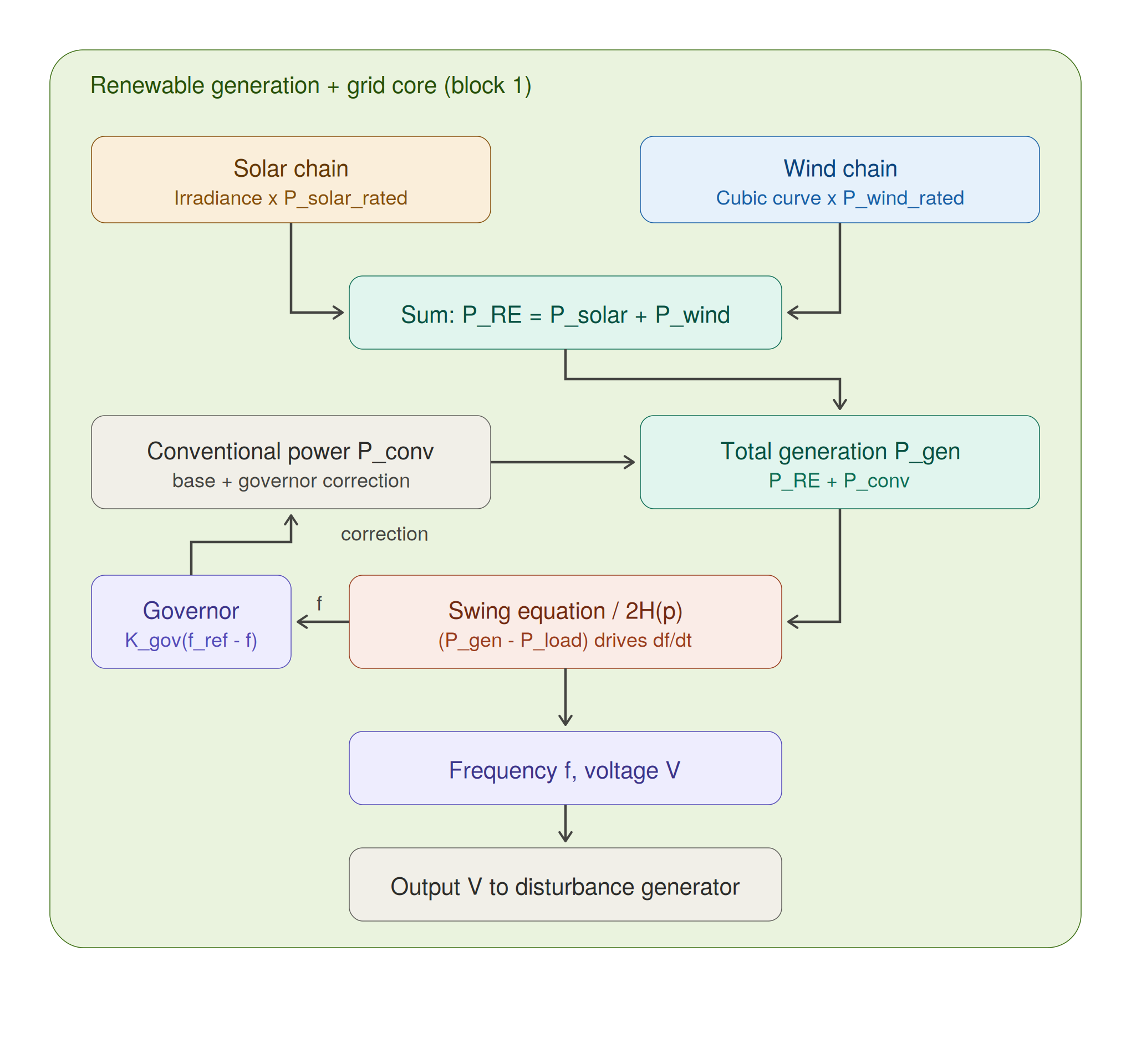}
    \caption{ Renewable Generation Subsystem}
    \label{fig:mc_pfail}
\end{figure}

\subsubsection{Solar Power Model}

Solar generation is modeled as a time-varying signal with
superimposed stochastic variability to capture the effect of cloud
cover and irradiance fluctuations. The governing equation is:
\begin{equation}
  P_\text{solar}(t) = P_\text{solar,rated} \cdot G(t)
  \label{eq:solar}
\end{equation}
where $P_\text{solar,rated}$ is the solar capacity at the current
penetration level and $G(t) \in [0,\,1]$ is the normalized
time-varying irradiance function, modeled as a slowly varying base
profile (representing the diurnal solar curve) plus a zero-mean
stochastic component representing cloud-induced variability. The
Simulink implementation follows the signal chain:
\begin{equation*}
  \texttt{[Signal Builder]} \to \texttt{[Sum]} \to
  \texttt{[Gain]} \to P_\text{solar}
\end{equation*}
with a Band-Limited White Noise block feeding into the Sum block to
inject stochastic variability. The Gain block scales the normalized
output to MW.

\subsubsection{Wind Power Model}

Wind generation is modeled with greater randomness than solar,
reflecting the higher short-term variability of wind resources. A
physically motivated cubic relationship between wind speed and power
output is incorporated~\cite{li2017voltage}:
\begin{equation}
  P_\text{wind}(t) = \tfrac{1}{2}\,\rho\,A\,v^3
                   = k\bigl[v_\text{mean} + v_\text{noise}(t)\bigr]^3
  \label{eq:wind}
\end{equation}
where $\rho$ is air density (kg/m$^3$), $A$ is the swept rotor area
(m$^2$), $v$ is wind speed (m/s), and $k$ is a lumped scaling
constant. The fluctuation $v_\text{noise}(t)$ is generated by a
Band-Limited White Noise block whose power spectral density
corresponds to a wind-speed standard deviation of approximately
0.5~m/s about a 3~m/s mean (a turbulence intensity of roughly 15\%,
consistent with field measurements). This disturbance amplitude is
held fixed across all penetration scenarios.

\subsection{Conventional Generation and Frequency Regulation}

The conventional generation block provides a base output supplemented
by a simplified governor response. The frequency dynamics of the
combined system follow the swing equation~\cite{li2020escr}:
\begin{equation}
  \frac{df}{dt} = \frac{P_\text{gen} - P_\text{load}}{2H(p)}
  \label{eq:swing}
\end{equation}
where the inertia constant $H(p)$ now depends on penetration through
\eqref{eq:inertia}, and
\begin{equation}
  P_\text{gen}(t) = P_\text{solar}(t) + P_\text{wind}(t)
                    + P_\text{conv}(t).
  \label{eq:combined_re}
\end{equation}
The governor response is modeled as:
\begin{equation}
  \Delta P_\text{conv} = K_\text{gov}\,(f_\text{ref} - f)
  \label{eq:governor}
\end{equation}
where $K_\text{gov}$ is the governor gain and $f_\text{ref} = 60$~Hz
is the reference frequency. Because $H$ falls as conventional capacity
is displaced, an identical power imbalance produces a larger frequency
excursion at high penetration than at low penetration---the physical
mechanism by which penetration degrades reliability in this model.

\subsection{Disturbance Generator}
\label{sec:disturbance}

\subsubsection{Voltage Dip Logic}

Voltage dips represent temporary reductions in grid voltage magnitude
(e.g., from 1.0~pu to 0.7~pu) caused by faults, load transients, or
renewable intermittency events. The Simulink implementation uses: (i)
a Uniform Random Number block (minimum 0, maximum 1, sample time
0.1~s); (ii) a Relational Operator comparing the random number against
a threshold of 0.98, so dips occur approximately 2\% of the time; and
(iii) a Pulse Generator (amplitude 0.3~pu, time-based) setting the
dip magnitude and duration when triggered. The resulting dip signal
$V_\text{dip}$ is subtracted from the nominal grid voltage
$V_\text{grid}$.

\subsubsection{Outage Logic and Disturbance Justification}

Full outages represent complete loss of grid voltage ($V = 0$). A
Pulse Generator (amplitude~1, period~20~s, pulse width~10\%) generates
a periodic outage signal, meaning the grid is unavailable
approximately 10\% of the simulation time. This figure is chosen to
represent the moderate-to-severe supply reliability characteristic of
many emerging-market grids; for context, utilities in such regions
frequently report annual unavailability and System Average Interruption
Duration Index (SAIDI) values far in excess of those in mature grids,
and a 10\% unavailability window provides a deliberately stringent
stress test rather than a best-case scenario. The 2\% dip probability
and 10\% outage fraction are held identical across all penetration
levels so that the penetration sweep isolates the effect of reduced
inertia (Section~\ref{sec:substitution}) from any change in external
grid disturbance. The grid status signal is:
\begin{equation}
  \text{Grid\_Status} = 1 - \text{Pulse\_Generator\_Output}
  \label{eq:grid_status}
\end{equation}
When the pulse output is 0, Grid\_Status = 1 (normal); when the pulse
is 1, Grid\_Status = 0 (outage).

\subsubsection{Combined Disturbed Voltage}

The disturbed voltage signal is assembled as:
\begin{equation}
  V_\text{disturbed} = (V_\text{grid} - V_\text{dip})
                       \cdot \text{Grid\_Status}
  \label{eq:vdisturbed}
\end{equation}

\subsection{Data Center Power System and Backup Logic}

\subsubsection{Grid Availability Detection}

The disturbed voltage $V_\text{disturbed}$ is monitored continuously.
A Compare-to-Constant block (operator $\leq$, constant 0.9~pu) outputs
1 if voltage is in a dip or outage condition. A Logical NOT inverts
this to produce Grid\_Available (1~=~healthy, 0~=~fault).

\subsubsection{Battery State of Charge Model}

Battery SOC is tracked via integration of discharge power relative to
total energy capacity:
\begin{equation}
  \text{SOC}(t) = \text{SOC}(t-\Delta t)
                  - \int \frac{P_\text{battery}}{E_\text{battery}}\,dt
  \label{eq:soc}
\end{equation}

\subsubsection{Generator Startup Timer}

Diesel generators require a startup sequence before they can accept
load. The 5-second startup delay reflects standard operational
practice: fault detection requires $\sim$0.5--1~s, mechanical
cranking and compression buildup requires $\sim$2--4~s, and frequency
synchronization requires an additional $\sim$0.5--1~s, totaling
3--10~s depending on generator type and condition. The Simulink
implementation uses an Integrator block that counts elapsed seconds
since grid failure, with External Reset (rising edge) connected to
Grid\_Available---resetting when the grid recovers. A Relational
Operator ($>T_\text{delay}$, $T_\text{delay} = 5$~s) produces
Generator\_Ready~$=1$ once the startup sequence is complete.

\subsubsection{Three-Stage Power Priority Selector}

The data center's power continuity is maintained through three
cascaded Switch blocks implementing a priority hierarchy:
\begin{itemize}
  \item \textbf{Switch~1 (Grid Priority):} Control input~$=$
    Grid\_Available. If healthy, passes $P_\text{Grid}$ to the load;
    otherwise passes output of Switch~2.
  \item \textbf{Switch~2 (Battery Priority):} Control input~$=$
    NOT(Battery\_Empty). If battery has charge, passes
    $P_\text{Battery}$; otherwise passes output of Switch~3.
  \item \textbf{Switch~3 (Generator Priority):} Control input~$=$
    Generator\_Ready. If generator is online, passes
    $P_\text{Generator}$; otherwise outputs constant~0 (total power
    failure).
\end{itemize}
A Failure Detection block uses a three-input Logical AND of (NOT
Grid\_Available), (Battery\_Empty), and (NOT Generator\_Ready) to
produce the Total\_Failure\_Flag---active only when all three backup
stages are simultaneously unavailable. A Bus Creator aggregates key
signals for visualization: $P_\text{to\_Load}$, SOC,
Total\_Failure\_Flag, Grid\_Available, and Generator\_Ready.

\subsection{Cooling and Thermal Model}
\subsubsection{Governing Energy Balance Equation}

The data center thermal environment is modeled as a first-order
dynamic system governed by the energy balance equation:
\begin{equation}
  C\,\frac{dT}{dt} = P_\text{IT} - P_\text{cooling}
                     - k_\text{leak}(T - T_\text{amb})
  \label{eq:thermal}
\end{equation}
where:
\begin{itemize}
  \item $C$ is the effective thermal capacitance of the data hall
    (MJ/$^{\circ}$C);
  \item $P_\text{IT} = 20$~MW is the constant IT heat load;
  \item $P_\text{cooling} = 1.2\,P_\text{IT}$ when cooling power is
    available (20\% over-provisioned), and zero when interrupted;
  \item $k_\text{leak}$ is the heat transfer coefficient governing
    passive thermal exchange with the outside environment;
  \item $T_\text{amb} = 30^{\circ}$C is the external ambient
    temperature.
\end{itemize}
The ambient leakage term $k_\text{leak}(T - T_\text{amb})$ ensures
that temperature drifts toward the ambient value during total power
failure rather than rising unboundedly, providing physically realistic
behavior.

\subsubsection{Thermal Failure Detection}

Two threshold comparisons are implemented:
\begin{itemize}
  \item \textbf{Thermal Stress Warning:} A Compare-to-Constant block
    ($>35^{\circ}$C) generates a continuous stress signal. Its
    time-integral (Degree-Seconds above 35$^{\circ}$C) provides the
    Thermal Magnitude Risk metric.
  \item \textbf{Thermal Failure Flag:} A Compare-to-Constant block
    ($>40^{\circ}$C) generates a binary failure indicator, consistent
    with the ASHRAE Class~A2 allowable upper limit~\cite{ashrae2015}.
\end{itemize}

\subsection{Monte Carlo Sensitivity Analysis}
\label{sec:montecarlo}

Because the solar, wind, and voltage-dip processes are stochastic, any
single simulation is one realization among many. To assess the
\emph{sensitivity} of peak temperature and thermal failure to the
penetration level---and to test whether the failure threshold is
robust rather than an artifact of a particular random sequence---a
Monte~Carlo procedure was implemented around the Simulink model \cite{thesis2018}. This follows from power systems research combining Matlab/Simulink models with Monte~Carlo methods to model renewable energy deployment to meet probabilistic models of different loads \cite{esd,cises}.

For each penetration level $p \in \{5,25,40,50,55,60,70,80,90\}\%$,
the renewable/conventional capacity split and the inertia constant
$H(p)$ are set according to \eqref{eq:penetration} and
\eqref{eq:inertia}. The model is then simulated $N = 50$ times. On each
run, an independent random seed is injected into every stochastic
source, so that the 50 runs are statistically independent realizations
of the same operating point. For each run the peak data-hall
temperature and the binary thermal failure outcome ($T>40^{\circ}$C at
any time) are recorded. The thermal failure probability at each level
is estimated as the fraction of runs that fail, and the
peak-temperature distribution is summarized by its mean and spread. The
driver is implemented using MATLAB's \texttt{Simulink.SimulationInput}
interface, which allows the penetration-dependent parameters and the
per-run seeds to be set programmatically without modifying the model
between runs. For each of the $9 \times 50 = 450$ simulation runs, the
model variables are assigned as summarized in
Table~\ref{tab:mc_params}: the three generation ratings and the inertia
constant are functions of the penetration level $p$, while an
independent random seed is injected into each stochastic source so that
every run is a distinct realization.

\begin{table}[H]
  \centering
  \caption{Per-Run Variable Assignment in the Monte Carlo Driver}
  \label{tab:mc_params}
  \renewcommand{\arraystretch}{1.3}
  \begin{tabular}{L{2.3cm} L{2.6cm} L{2.6cm}}
    \toprule
    \textbf{Model Variable} & \textbf{Assigned Value} & \textbf{Role} \\
    \midrule
    \texttt{P\_solar\_rated} & $P_\text{total}\,p/2$ & Solar capacity (rises with $p$) \\
    \texttt{P\_wind\_rated}  & $P_\text{total}\,p/2$ & Wind capacity (rises with $p$) \\
    \texttt{P\_conv\_rated}  & $P_\text{total}\,(1-p)$ & Conventional capacity (falls with $p$) \\
    \texttt{H\_sys}          & Eq.~\eqref{eq:inertia} & Inertia constant (falls with $p$) \\
    Noise/dip seed           & $5000+s$ (run index $s$) & Independent stochastic realization \\
    \bottomrule
  \end{tabular}
\end{table}

\section{Simulation Assumptions}

\subsection{Assumption Justification Summary}

The key simulation assumptions and their justifications are summarized
in Table~\ref{tab:assumptions}.

\begin{table}[H]
  \centering
  \caption{Simulation Assumption Justification}
  \label{tab:assumptions}
  \renewcommand{\arraystretch}{1.25}
  \begin{tabular}{L{2.4cm} C{1.6cm} L{3.8cm}}
    \toprule
    \textbf{Assumption} & \textbf{Value} & \textbf{Justification / Source} \\
    \midrule
    Thermal failure threshold  & 40$^{\circ}$C  & ASHRAE Class~A2 allowable limit~\cite{ashrae2015} \\
    Thermal stress threshold   & 35$^{\circ}$C  & ASHRAE recommended range upper bound~\cite{ashrae2015} \\
    Generator startup delay    & 5~s            & Diesel generator: detection + crank + sync \\
    Battery capacity           & 100~kWh / 10~MW & UPS bridging; $\approx$18~s at 20~MW~\cite{uptime2022} \\
    Cooling over-provisioning  & 1.2$\times$ IT load & Standard data center design practice~\cite{vasques2019} \\
    Ambient temperature        & 30$^{\circ}$C  & Conservative warm-climate assumption \\
    Outage frequency           & $\sim$10\% of time & Stringent emerging-market grid stress test; held fixed across all levels \\
    Dip probability            & $\sim$2\% of time & Held fixed across all levels to isolate inertia effect \\
    Inertia scaling            & $H \propto P_\text{conv}$ & Reduced-order proxy for inertia from displaced synchronous machines \\
    \bottomrule
  \end{tabular}
\end{table}

\section{Results and Discussion}
\label{sec:results}

This section analyzes system performance under varying renewable
penetration levels. The framework was first run deterministically to
establish baseline temperature trajectories, and then subjected to the
Monte~Carlo sensitivity analysis of Section~\ref{sec:montecarlo}
(50 stochastic realizations at each of nine penetration levels from
5\% to 90\%). Results are interpreted across three performance bands.

\subsection{Low Penetration (5\%--50\%)}

\begin{figure}[H]
    \centering
    \includegraphics[width=\linewidth]{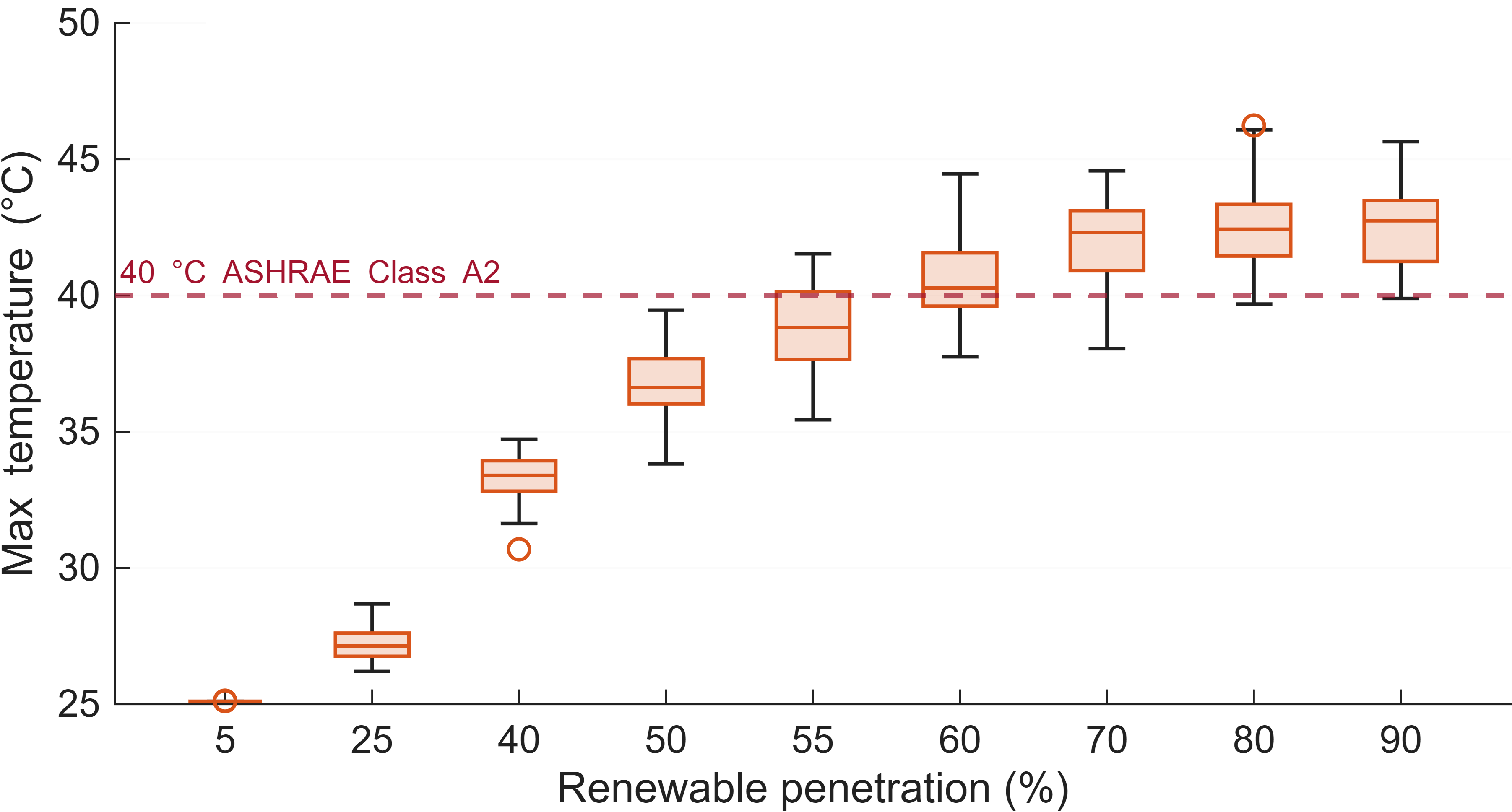}
    \caption{Distribution of peak data-hall temperature
    versus renewable penetration (50 Monte~Carlo runs per level). Boxes
    span the interquartile range; the dashed line marks the
    40$^{\circ}$C ASHRAE Class~A2 limit.}
    \label{fig:mc_box}
\end{figure}

At low-to-moderate penetration the system remains thermally safe in
every Monte~Carlo realization. Across 5\%--50\% penetration the thermal
failure probability is 0\%, and the peak-temperature distribution
(Fig.~3) rises smoothly from a mean of 25.1$^{\circ}$C at 5\% to
36.8$^{\circ}$C at 50\%, remaining below the 40$^{\circ}$C limit even
at the upper whisker. Conventional generation dominates the supply mix
in this band, system inertia remains high ($H \geq 3.75$), and frequency
excursions following disturbances stay small. Backup systems are
exercised but not overwhelmed; the battery bridges individual
disturbance events and the cooling system recovers between them. The
growth of the distribution's spread with penetration (a standard
deviation rising from near zero to about 1.2$^{\circ}$C) is itself
informative: as inertia falls, outcomes become not only hotter but more
variable, an early statistical signature of approaching instability.

\subsection{Transition Band (55\%--60\%)}

The reliability transition is sharp and occurs in the 55\%--60\% band.
At 55\% penetration the thermal failure probability rises from zero to
30\%, with a mean peak temperature of 38.8$^{\circ}$C and an upper
whisker that crosses the 40$^{\circ}$C limit. At 60\% penetration the
failure probability reaches 58\% and the mean peak temperature
(40.6$^{\circ}$C) sits essentially on the ASHRAE limit. This band marks
the qualitative shift from a thermally safe system to a failure-prone
one: roughly half of all stochastic realizations now breach the limit,
so reliability can no longer be guaranteed by the standard backup
architecture. The location of this transition---driven by the inertia
reduction of \eqref{eq:inertia} rather than by any change in the
imposed disturbance---is the central quantitative result of the study.

\subsection{High Penetration (70\%--90\%)}

\begin{figure}[H]
    \centering
    \includegraphics[width=\linewidth]{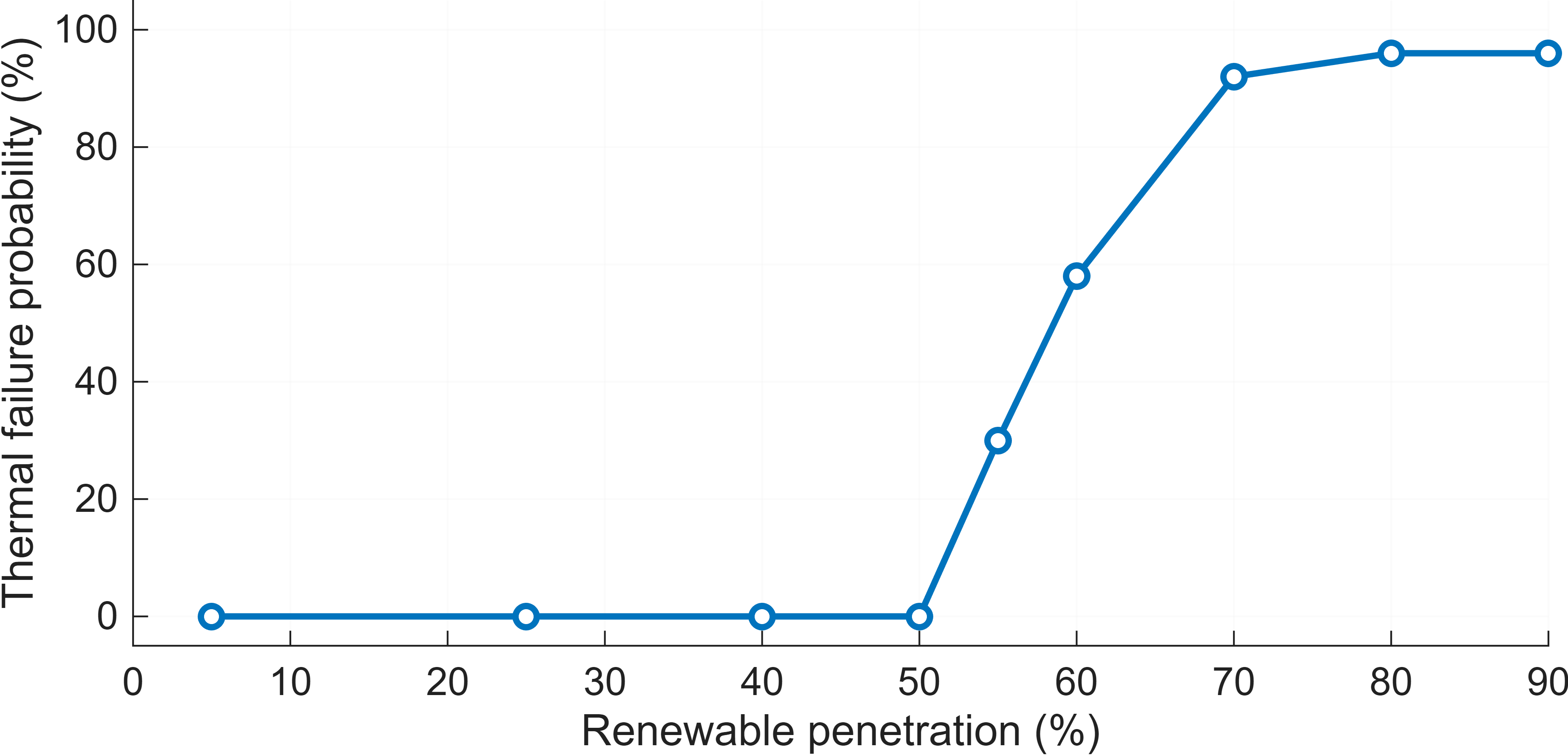}
    \caption{ Thermal failure probability versus renewable
    penetration across the Monte~Carlo ensemble. Failure probability is
    zero up to 50\%, rises steeply through the 55\%--60\% transition
    band, and saturates near certainty beyond 70\%.}
    \label{fig:mc_pfail}
\end{figure}

Beyond 70\% penetration the system is almost always in failure. The
thermal failure probability reaches 92\% at 70\% penetration and
saturates at 96\% for 80\% and 90\% penetration (Fig.~4), with mean
peak temperatures plateauing near 42--43$^{\circ}$C. In this regime the
system inertia has fallen to $H \leq 2.85$, frequency excursions are
large, and the disturbance environment depletes the battery faster than
the cooling system can recover. The failure mechanism is not a single
catastrophic outage but the cumulative thermal effect of repeated
short-duration disturbances: each individual event is survivable---the
generator starts, the battery bridges the gap, and electrical supply is
restored---but the thermal system, governed by the slower dynamics of
heat accumulation and dissipation, does not recover between events. This
thermal inertia effect, identified conceptually by
Vasques~et~al.~\cite{vasques2019}, is here demonstrated quantitatively
across the full penetration range.

\subsection{Key Findings}

The Monte~Carlo results across all penetration scenarios are summarized
in Table~\ref{tab:results} and support the following conclusions:

\begin{table}[H]
  \centering
  \caption{Monte Carlo Results by Penetration Level (50 runs/level)}
  \label{tab:results}
  \renewcommand{\arraystretch}{1.2}
  \begin{tabular}{C{0.9cm} C{0.8cm} C{1.5cm} C{1.6cm} C{1.0cm}}
    \toprule
    \textbf{Pen.\ (\%)} & \textbf{$H$} & \textbf{Mean Max $T$ ($^{\circ}$C)} & \textbf{Fail Prob.\ (\%)} & \textbf{Std ($^{\circ}$C)} \\
    \midrule
    5  & 5.77 & 25.1 & 0   & 0.00 \\
    25 & 4.88 & 27.2 & 0   & 0.56 \\
    40 & 4.20 & 33.4 & 0   & 0.82 \\
    50 & 3.75 & 36.8 & 0   & 1.22 \\
    55 & 3.52 & 38.8 & 30  & 1.51 \\
    60 & 3.30 & 40.6 & 58  & 1.58 \\
    70 & 2.85 & 42.1 & 92  & 1.46 \\
    80 & 2.40 & 42.4 & 96  & 1.47 \\
    90 & 1.95 & 42.6 & 96  & 1.40 \\
    \bottomrule
  \end{tabular}
\end{table}

\begin{itemize}
  \item Thermal failure probability increases monotonically with
    renewable penetration, remaining at 0\% up to 50\%, rising through
    a transition band at 55\%--60\%, and saturating at
    $\geq$92\% beyond 70\%.
  \item Thermal risk, not direct electrical failure, is the dominant
    failure mechanism at high penetration. The battery successfully
    hands off to the generator in most individual events, but
    cumulative thermal accumulation under low inertia drives failure.
  \item Reduced system inertia is the physical driver: with the imposed
    disturbance held fixed across all levels, the reliability
    transition is produced entirely by the substitution of synchronous
    conventional capacity by inverter-based renewables.
  \item The 55\%--60\% penetration band represents a qualitative
    transition point where system behavior shifts from
    degraded-but-manageable to failure-prone, providing a concrete
    planning threshold for operators in emerging markets.
\end{itemize}

\section{Conclusion}

This paper presented a unified MATLAB/Simulink simulation framework to
evaluate the impact of renewable energy grid penetration on data center
reliability through a coupled electro-thermal analysis. The model
integrates stochastic solar and wind generation, an inertia-dependent
swing-equation grid core, realistic grid disturbance generation
(voltage dips and outages), a three-stage data center backup
architecture (UPS battery bridge $\to$ diesel generator $\to$ total
failure), and a first-order thermal model with ambient leakage, all
grounded in published standards and engineering practice. Penetration
is represented by generation substitution with inertia scaling, so that
reliability degradation emerges from the generation mix rather than from
prescribed disturbance levels.

A Monte~Carlo sensitivity analysis of 50 stochastic realizations per
level, spanning 5\%--90\% penetration, establishes the central finding:
thermal failure probability is zero up to 50\% penetration, rises
sharply through a 55\%--60\% transition band, and saturates near
certainty beyond 70\%. Thermal failure emerges as the primary
reliability failure mode and does so before complete electrical failure
occurs. The mechanism is the cumulative thermal inertia effect of
repeated short-duration disturbances under progressively reduced system
inertia, each event individually survivable by the electrical backup
system but collectively sufficient to drive data center temperatures
beyond the ASHRAE Class~A2 limit of 40$^{\circ}$C.

A key contribution is the identification of thermal risk as the
dominant failure mechanism in renewable-heavy grids, emphasizing the
need for coordinated design of grid control systems and data center
infrastructure to ensure reliable operation in emerging markets. For
data center operators and grid planners aggressively pursuing renewable
targets, reliability frameworks must evolve beyond purely electrical
metrics to encompass integrated electro-thermal analysis.

Recommended directions for future work include extension of the
Monte~Carlo sensitivity analysis to jointly vary backup configuration
and disturbance parameters and investigation of demand response and
predictive thermal pre-cooling as mitigation strategies~\cite{chauhan}, Future work could also pursue explicit
modeling of synthetic inertia and fast frequency response from
inverter-based resources, replacement of the reduced-order inertia
relation with a full electromechanical machine model, extension of the
model to multi-zone data center architectures, and incorporation of
real-world data center operational data through industry partnerships.



\begin{thebibliography}{00}

\bibitem{ma2021}
X.~Ma, C.~Zhang, S.~Li, and X.~Yang,
``A Data-Driven Based Energy Consumption Modeling for Heterogeneous
Servers in Data Centers,''
\textit{2021 IEEE 5th Conf. on Energy Internet and Energy System
Integration (EI2)}, Taiyuan, China, 2021, pp.~3109--3114,
doi:~10.1109/EI252483.2021.9713131.

\bibitem{li2019}
Y.~Li, Y.~Chi, X.~Wang, X.~Tian, and J.~Jianqing,
``Practices and Challenge on Planning with Large-scale Renewable
Energy Grid Integration,''
\textit{2019 IEEE 3rd Conf. on Energy Internet and Energy System
Integration (EI2)}, Changsha, China, 2019, pp.~118--121,
doi:~10.1109/EI247390.2019.9062091.

\bibitem{iea2023}
International Energy Agency,
\textit{Renewables 2023 Report},
IEA Publications, Paris, 2023.

\bibitem{uptime2022}
J.~Davis, D.~Bizo, A.~Lawrence, O.~Rogers, and M.~Smolaks,
``Uptime Institute Global Data Center Survey 2022,''
Uptime Institute, 14~September 2022.

\bibitem{powerafrica16}
J. Thornburg, T. S. Ustun and B. Krogh, "Smart microgrid operation simulator for management and electrification planning," 2016 IEEE PES PowerAfrica, Livingstone, Zambia, 2016, pp. 1-5, doi: 10.1109/PowerAfrica.2016.7556558.

\bibitem{acm}
J. Thornburg, B. Krogh, and T. S. Ustun, ``Stochastic Simulator for Smart Microgrid Planning," In Proceedings of the 7th Annual Symposium on Computing for Development (ACM DEV '16), Association for Computing Machinery, New York, NY, USA, no. 22,pp. 1–4, 2016, doi: 10.1145/3001913.3006631

\bibitem{powerafrica17}
J. Thornburg and B. Krogh, "Simulating energy management strategies for microgrids with smart meter demand management," 2017 IEEE PES PowerAfrica, Accra, Ghana, 2017, pp. 600-605, doi: 10.1109/PowerAfrica.2017.7991294.

\bibitem{yan2019}
L.~Yan, C.~Yongning, T.~Haiyan, T.~Xinshou, Z.~Zhankui, and
J.~Jianqing,
``Common Focus and New Requirement on Technical Standards of Renewable
Energy Grid Integration,''
\textit{2019 Chinese Automation Congress (CAC)}, Hangzhou, China,
2019, pp.~3719--3723,
doi:~10.1109/CAC48633.2019.8996943.

\bibitem{li2017voltage}
Y.~Li et al.,
``Study on voltage control in distribution network with renewable
energy integration,''
\textit{2017 IEEE Conf. on Energy Internet and Energy System
Integration (EI2)}, Beijing, China, 2017, pp.~1--5,
doi:~10.1109/EI2.2017.8245755.

\bibitem{li2020escr}
Y.~Li et al.,
``Research on Capacity Planning of Renewable Energy Grid Integration
Based on Effective Short Circuit Ratio,''
\textit{2020 IEEE Sustainable Power and Energy Conf. (iSPEC)},
Chengdu, China, 2020, pp.~622--627,
doi:~10.1109/iSPEC50848.2020.9351108.

\bibitem{zhang2013}
X.~Zhang, J.-J.~Lu, X.~Qin, and X.-N.~Zhao,
``A high-level energy consumption model for heterogeneous data
centers,''
\textit{Simulation Modelling Practice and Theory}, vol.~39, 2013,
ISSN~1569-190X.

\bibitem{nrel2010}
NREL,
``Western Wind and Solar Integration Study,''
National Renewable Energy Laboratory, Rep. TP-550-47434, 2010.

\bibitem{ieee1547}
``IEEE Standard for Interconnection and Interoperability of
Distributed Energy Resources with Associated Electric Power Systems
Interfaces,''
\textit{IEEE Std 1547-2018} (Revision of IEEE Std 1547-2003),
pp.~1--138, 6~April 2018,
doi:~10.1109/IEEESTD.2018.8332112.

\bibitem{vasques2019}
T.~L.~Vasques, P.~Moura, and A.~de~Almeida,
``A review on energy efficiency and demand response with focus on
small and medium data centers,''
\textit{Energy Efficiency}, vol.~12, pp.~1399--1428, 2019.

\bibitem{wu2017}
W.~Wu, W.~Lin, and Z.~Peng,
``An intelligent power consumption model for virtual machines under
CPU-intensive workload in cloud environment,''
\textit{Soft Computing}, vol.~21, pp.~5755--5764, 2017.

\bibitem{prodan2025generative}
A. Prodan et al., ``Generative AI Data Centres for Renewable Energy Integration and Grid Stability: Fostering a Sustainable Economic Future", SSRN, [Preprint], January 2025, doi: 10.2139/ssrn.5111504.

\bibitem{ashrae2015}
ASHRAE,
\textit{Thermal Guidelines for Data Processing Environments},
4th~ed., American Society of Heating, Refrigerating and
Air-Conditioning Engineers, Atlanta, GA, 2015.

\bibitem{thesis2018}
J. A. Thornburg, ``A tool for probabilistic evaluation of microgrid operating strategies with demand side management,” Ph.D. dissertation, Carnegie Mellon University, Dec. 2018.

\bibitem{esd}
J. Thornburg, B. H. Krogh, ``A tool for assessing demand side management and operating strategies for isolated microgrids," Energy for Sustainable Development, vol.~64, pp.~15--24, 2021, doi: 10.1016/j.esd.2021.06.008.

\bibitem{cises}
J. A. Thornburg, "A Probabilistic Tool for Modeling Smart Microgrids with Renewable Energy and Demand Side Management," 2022 International Conference on Computational Intelligence and Sustainable Engineering Solutions (CISES), Greater Noida, India, 2022, pp. 188-195, doi: 10.1109/CISES54857.2022.9844342.

\bibitem{koomey2011}
J.~G.~Koomey,
``Growth in Data Center Electricity Use 2005 to 2010,''
Analytics Press, Oakland, CA, August 2011.

\bibitem{chauhan}
M. A. Chauhan, "AI-Driven Predictive Control for Data Center HVAC Systems," Heat Pumping Technologies MAGAZINE, vol. 43, no. 3, 2025, doi: 10.23697/w508-4y55.

\bibitem{mavisclara2025ai}
O. A. Mavisclara, I. I. Oshobugie, T. O. Atoyebi, A. A. Bolaji, O. O. Akadiri, C. N. Anulika, and K. Okafor, 
``The AI-Driven Energy Surge: A comprehensive review of sustainable power solutions for data centers,'' 
Global Journal of Engineering and Technology Advances, vol. 24, no. 03, pp. 328–344, 2025.



\end{thebibliography}
\end{document}